\documentclass[letter]{aa}     % for the letters

\usepackage{graphicx}
\usepackage{txfonts}
\usepackage{lipsum}
\usepackage{subcaption}         % necessary for continued figures, example in section 3
\usepackage{lscape}             % to rotate a single page table, example in appendix.
\usepackage{placeins}           % useful with \FloatBarrier, to keep 
\usepackage[normalem]{ulem}
\usepackage{xcolor}

\newcommand{\phdelcites}{\let\phOrigCitep\citep\let\phOrigCitet\citet\let\phOrigCite\cite\let\phOrigCitealt\citealt\renewcommand{\citep}[1]{\mbox{\phOrigCitep{##1}}}\renewcommand{\citet}[1]{\mbox{\phOrigCitet{##1}}}\renewcommand{\cite}[1]{\mbox{\phOrigCite{##1}}}\renewcommand{\citealt}[1]{\mbox{\phOrigCitealt{##1}}}}

\definecolor{pietrocolor}{RGB}{255, 182, 193}
\usepackage{comment}

\begin{document}

%Limited to 3000 words (four or five pages) but can have unlimited supporting material as appendices. 

   \title{Mutual impedance probes as a new tool \\for ion diagnostics in planetary exploration}

   \author{M. Pallu\inst{1}\corrauth{melody.pallu@cnrs-orleans.fr}    
        \and P. Henri\inst{1,2}\email{pierre.henri@cnrs-orleans.fr}
        \and P. Dazzi\inst{3}\email{pietro.dazzi@kuleuven.be}
        \and G. Wattieaux\inst{4}\email{gaetan.wattieaux@laplace.univ-tlse.fr}
        }

   \institute{LPC2E, CNRS, University of Orleans, CNES, Orléans, France
   \and Lagrange, Observatoire Côte d'Azur, Université Côte d'Azur, CNRS, Nice, France
   \and Centre for Mathematical Plasma Astrophysics, Department of Mathematics, KU Leuven, Leuven, Belgium
   \and Univ Toulouse, Toulouse INP, CNRS, LAPLACE, Toulouse, France}

  \abstract
   {Mutual impedance measurements enable in situ plasma diagnostics aboard space missions such as the joint ESA/JAXA BepiColombo, ESA JUICE and ESA Comet Interceptor missions: signals injected at discrete frequencies through emitting antennas induce voltages on receiving antennas, from which properties such as the electron density and temperature can be derived. Accurate interpretation of the measured spectra requires 
   modeling of the instrumental response, which is well established for electrons, whereas the ion contribution has only been addressed in simplified frameworks. Mutual impedance probes have so far never been employed for ion diagnostics.}
   {We aim to extend the instrumental response model of mutual impedance probes to ion kinetic effects, to describe ion signatures in their spectra.}
    {We derive the longitudinal dielectric function of an electron-ion plasma within the linear Vlasov-Poisson formalism, including Landau damping, validate it against the WHAMP solver, and compute mutual impedance spectra for a Rosetta RPC-MIP-like probe, for both protons and water ions, and for ratio of electron to ion temperature 
    from 1 to 30.}
   {We find that ion diagnostics are achievable through mutual impedance measurements: ion acoustic wave (IAW) signatures appear at frequencies of the order of the ion plasma frequency $f_{pi}=f_{pe}\sqrt{m_e/m_i}$, i.e. $f_{pi,\mathrm{H^+}}\simeq 2.3\%\,f_{pe}$ for protons and $f_{pi,\mathrm{H_2O^+}}\simeq 0.55\%\,f_{pe}$ for water ions, with an amplitude increasing with $T_e/T_i$. Normalized to $f_{pi}$, the signature does not depend on the ion species, so that its amplitude constrains $T_e/T_i$ and, for a known $T_e/T_i$, its frequency constrains the ion mass.
   }
  {Mutual impedance experiments are promising for ion diagnostics in planetary plasmas where electrons are hotter than ions, such as cometary comae and planetary ionospheres, provided that their frequency range extends below the local ion plasma frequency (from $\sim$10~Hz to a few tens of kHz in the planetary environments considered.}

   {}


\maketitle
\nolinenumbers

%%%%%%%%%%%%%%%%%%%%%%%%%%%%%%%%%%%%%%%%%%%%%%%%%%%%%%%%%%%%%%
\section{Introduction and context}

Mutual impedance measurements \citep{Grard1968, Chasseriaux1972} 
provide in situ plasma diagnostics aboard space missions, by injecting signals at discrete frequencies through emitting antennas and recording the induced voltages on receiving antennas, from which electron density and temperature are derived.
The most recent instruments flown or selected are RPC-MIP on ESA's Rosetta \citep{trotignon_rpc-mip_2007}, PWI/AM$^2$P on ESA/JAXA BepiColombo \citep{kasaba_plasma_2020, Karlsson2020mefisto}, RPWI/MIME on ESA's JUICE \citep{wahlundetal2025}, and DFP-COMPLIMENT on the future ESA Comet Interceptor mission \citep{jones_comet_2024}.

Accurate interpretation of the measured spectra relies on precise modeling of the instrumental response. Successive refinements of this modeling have focused on so far refined for electrons: multiple and non-Maxwellian electron populations \citep{gilet_electrostatic_2017, gilet_mutual_2019}, the plasma sheath surrounding the probe \citep{wattieaux_rpc-mip_2019}, finite emission amplitudes \citep{bucciantini_situ_2022}, plasma inhomogeneities \citep{bucciantini_space_2023} and magnetized plasmas \citep{dazzi2025mutual}, the resulting models having recently been validated against in situ \citep{wattieaux_rpc-mip_2019} and laboratory \citep{dazzi2026labo} measurements. 
% + Ion neglected up to now
The ion contribution had earlier been addressed in simplified frameworks. For double-sphere dipoles in a plasma with monokinetic velocity distributions, \citet{Grard1968} predicted a resonance slightly above the ion plasma frequency when the probe is not larger than the Debye length and $T_e \gg T_i$, and proposed using it to infer the ion mass and $T_e/T_i$. With a two-fluid model, \citet{Homonick1973} predicted a broad resonance just below the ion plasma frequency in the admittance of a spherical probe, distinct for $T_e/T_i = 10$ but barely visible for $T_e = T_i$. \citet{Malingre1984radiation} showed with a kinetic description that ion acoustic waves dominate the potential of a point source below the ion plasma frequency, over a distance increasing with $T_e/T_i$, and, with a fluid model, that particle absorption by a solid electrode reduces their excitation.

Whether ions can be detected with mutual impedance experiments therefore remains an open question: the relevant frequencies usually lie below the instrument operating frequencies, and the ion signal is expected to be weak compared with the electron contribution. Specific plasma conditions, however, favor the development of ion acoustic waves (IAW), which may provide a channel to detect the ion population. IAW are commonly observed in space plasmas, e.g. in the solar wind \citep{Gurnett_Frank1978,Pisa2021}, at the Earth's bow shock \citep{Vasko2022}, on the magnetospheric side of the reconnecting dayside magnetopause \citep{Uchino2017}, where they are associated with cold ions \citep{Steinvall2021}, and in the cometary ionosphere of 67P/Churyumov-Gerasimenko \citep{gunelletal2017, gunell2021ion}.

Motivated by the need for accurate modeling of the ion population, this paper extends the mutual impedance instrumental response model to include a single ion population within the Vlasov-Poisson kinetic formalism, and identifies conditions under which the resulting ion signatures become observable. Compared with previous studies, it (i) computes the linear mutual impedance spectra, in amplitude and phase, covering both ion and electron responses, with a kinetic description that self-consistently includes Landau damping; (ii) applies this model to a quadrupolar probe geometry representative of flown instruments; and (iii) derives frequency requirements for future instruments from planetary targets of current and future missions. 

\vspace{-0.3cm}

%%%%%%%%%%%%%%%%%%%%%%%%%%%%%%%%%%%%%%%%%%%%%%%%%%%%%%%%%%%%%%
\section{Method: including ion contribution to the instrumental response model}
\label{sec:method}

\subsection{Mutual impedance response model}
\label{sec:method-model}

We adapt the method of \citet{gilet_electrostatic_2017}, developed for a plasma made of two Maxwellian electron populations, to one Maxwellian electron population and one Maxwellian ion population, with $n_e = n_i$ (quasi-neutrality). We define $T_e/T_i$, the electron-to-ion temperature ratio, and $m_i/m_e$, the ion-to-electron mass ratio. % 
% Governing equations and normalization
The dielectric response is derived from the Vlasov equations for both species, coupled to the Poisson equation, linearized and Fourier-transformed in space and time around Maxwellian distributions. Since we consider purely electrostatic fluctuations, for which the electric field is aligned with the wave vector, only the longitudinal component of the dielectric tensor is relevant; this scalar quantity is used throughout. Time, length, velocity and electric field are normalized to $\omega_{pe}^{-1}$, the electron Debye length $\lambda_{De}$, $v_{the} = \lambda_{De}\,\omega_{pe}$ and $(m_e/e)\,\lambda_{De}\,\omega_{pe}^2$, respectively, so that $\omega$ and $k$ are in units of $\omega_{pe}$ and $\lambda_{De}^{-1}$.

The resulting longitudinal dielectric function reads \citep{stix1992waves}: 
\begin{equation}
\label{eq:dielectric}
\varepsilon(k,\omega) = 1 - \frac{1}{(k\sqrt{2})^2} \cdot Z'(\zeta_e) - \frac{1}{(k\sqrt{2})^2}\frac{T_e}{T_i} \cdot Z'(\zeta_i),
\end{equation}
where $Z$ is the plasma dispersion function \citep{fried_plasma_nodate}, with arguments $\zeta_e$ and $\zeta_i$ for the electron and ion populations: 

\begin{equation}
\label{eq:doppler}
\zeta_e = \frac{\omega}{k\sqrt{2}},
\qquad
\zeta_i = \frac{\omega}{k\sqrt{2}} \sqrt{\frac{m_i}{m_e}\frac{T_e}{T_i}}
\end{equation}

The ion acoustic speed is $c_s = \sqrt{(k_BT_e + 3k_BT_i)/m_i}$, i.e. $c_s/v_{the} = \sqrt{(1+3T_i/T_e)\,m_e/m_i}$ in normalized units. 

The mutual impedance spectrum at each frequency $\omega$ is obtained by integrating $1/\varepsilon(k,\omega)$ over $k$, weighted by the antenna geometry, following the discrete spectral computation of \cite{wattieaux_rpc-mip_2019}, with a refined scheme (adaptive quadrature), implemented here to ensure numerical accuracy near the poles of $1/\varepsilon(k,\omega)$ associated with the plasma resonances. 
The integral is evaluated over \(k\in[0,+\infty[\), with the high-\(k\) contributions neglected, under the conditions detailed in Appendix A of Gilet et al. (2017).
The geometry is inspired by the RPC-MIP probe on board the ESA Rosetta orbiter \citep{trotignon_rpc-mip_2007}: four collinear spherical antennas of 2~cm radius, arranged symmetrically as receiver--emitter--emitter--receiver along a $\sim$1~m long boom, each receiver being located 40~cm from its closest emitter.

\vspace{-0.4cm}

\subsection{Application to planetary plasmas}
\label{sec:method-planets}

The formalism is generic with respect to the ion species, which enters only through the mass ratio $m_i/m_e$, but the resulting ion acoustic signature depends directly on this parameter: for given plasma conditions, heavier ions shift the ion acoustic frequency to lower values, scaling as $\sqrt{m_e/m_i}$, e.g. by a factor of $1/\sqrt{18} \approx 1/4.24$ from protons to water ions. We consider two representative ion species: protons, for solar wind and terrestrial plasmasphere conditions, and H$_2$O$^+$ ions (mass number 18), for cometary environments such as those encountered by Rosetta and for icy moon or water-rich planetary exospheres, all relevant to future missions possibly carrying mutual impedance instruments. This choice allows us to identify the frequency ranges over which ion signatures could be detected, providing guidance for the design or adaptation of future mutual impedance instruments.

\vspace{-0.3cm}

%%%%%%%%%%%%%%%%%%%%%%%%%%%%%%%%%%%%%%%%%%%%%%%%%%%%%%%%%%%%%%
\section{Results: validation of the model and effect of ions in mutual impedance spectra}
\label{sec:results}

\subsection{Dielectric validation}

\begin{figure}[ht!]
\centering
\includegraphics[width=.99\hsize]{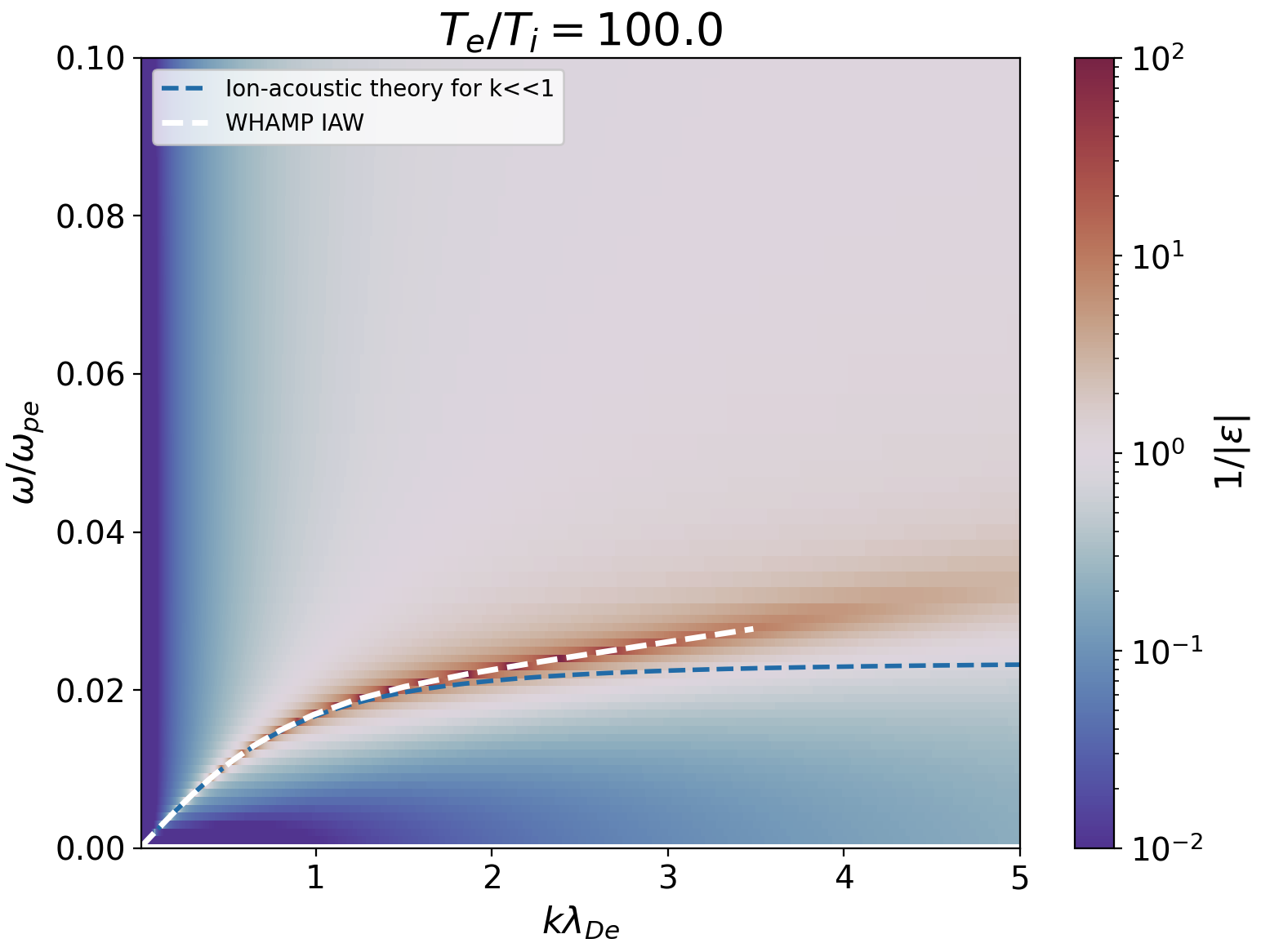}
\caption{Reciprocal of the dielectric function amplitude, $1/|\varepsilon|$, versus $k$ and $\omega$ (normalized to $\lambda_{De}^{-1}$ and $\omega_{pe}$), for electrons and protons with $T_e/T_i = 100$. The region of large $1/|\varepsilon|$ follows the ion acoustic dispersion relation. Blue and white dashed curves: long-wavelength analytical dispersion relation and dispersion relation computed with WHAMP, respectively. The associated movie is available online.}
\label{fig:epsilon_vSW0000}
\end{figure}

The ions considered here are protons; other ion species would yield the same qualitative conclusions (Sect.~\ref{sec:method-planets}). 
Figure~\ref{fig:epsilon_vSW0000} shows $1/|\varepsilon(k,\omega)|$ as a function of $k$ and $\omega$, which reveals the ion acoustic dispersion relation ($\varepsilon = 0$) as a region of large $1/|\varepsilon|$; the variation of its position and intensity with $T_e/T_i$ is illustrated by a movie provided online as Supplementary Material.

As expected, the ion acoustic branch lies well below $\omega_{pe}$, close to the proton plasma frequency $\omega_{pi} \simeq 0.023\,\omega_{pe}$. The zeros of Eq.~(\ref{eq:dielectric}) are in excellent agreement with the dispersion relation computed with the independent kinetic solver WHAMP \citep{ronnmark_whamp_1982} (white dashed line), which confirms the validity of the electron-ion dielectric formalism. In the long-wavelength limit ($k\lambda_{De} \ll 1$), our model also recovers the expected fluid approximation $\omega = (c_s/v_{the})\, k/\sqrt{1+k^2}$ (blue dashed line).

\vspace{-0.4cm}

\subsection{Ion signature in a mutual impedance spectrum}

\vspace{-0.1cm}

\begin{figure}[ht!]
\centering
\includegraphics[width=.99\hsize]{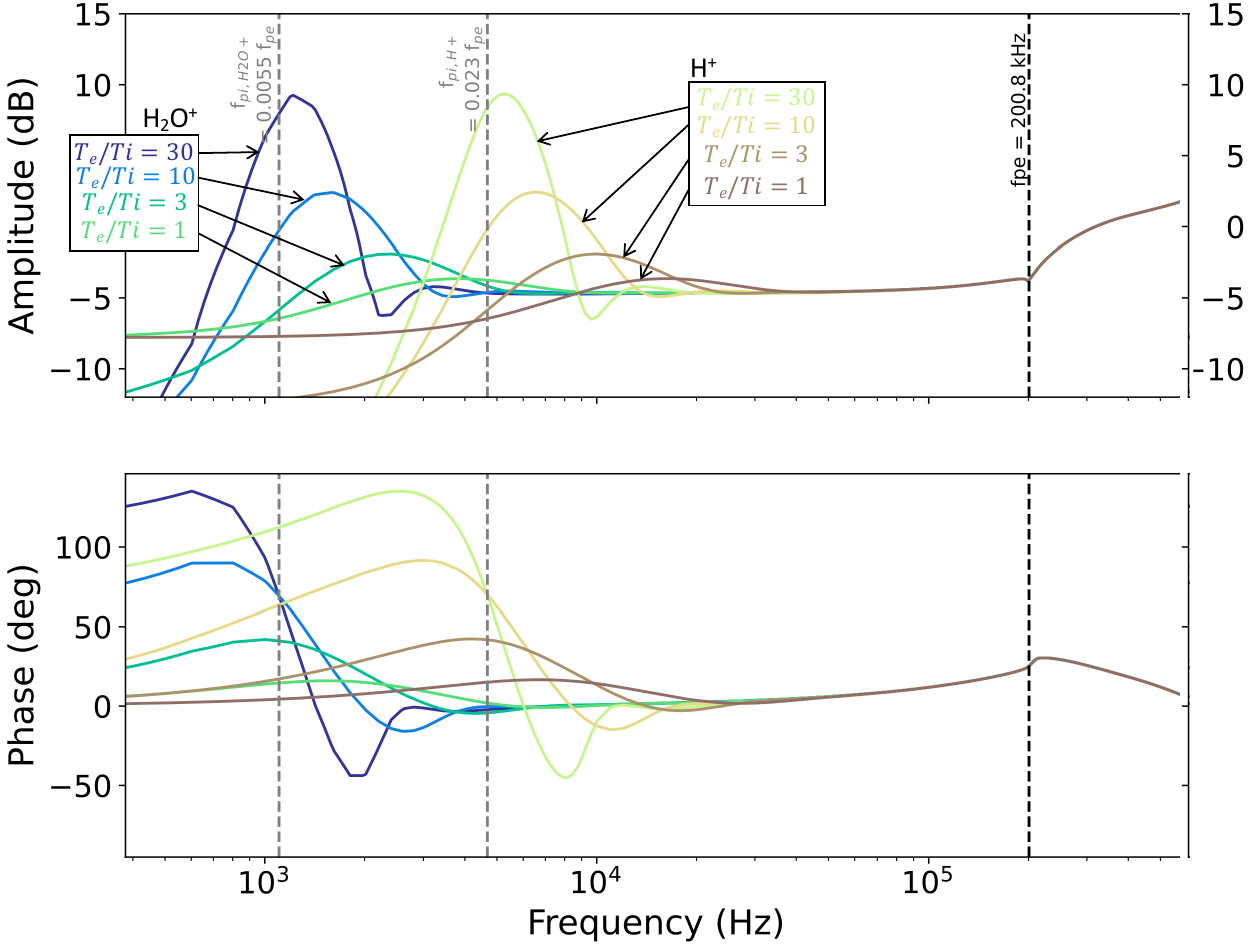}
\caption{Mutual impedance spectra (amplitude, top; phase, bottom) for different $T_e/T_i$, with $n_e = 500~\text{cm}^{-3}$ and $T_e = 1$~eV ($\lambda_{De} = 0.33$ m). Black dashed line: electron plasma frequency ($\simeq 200$~kHz). The ion acoustic signature appears above $f_{pi}$ for both species, approaching it as $T_e/T_i$ increases (grey dashed lines, $f_{pi,\mathrm{H^+}} \simeq 4.7$~kHz and $f_{pi,\mathrm{H_2O^+}} \simeq 1.1$~kHz). The associated movie is available online.}
\label{fig:spectra_vSW0000}
\end{figure}

Figure~\ref{fig:spectra_vSW0000} shows the synthetic mutual impedance spectra computed for protons (H$^+$) and water ions (H$_2$O$^+$), the antenna geometry of Sect.~\ref{sec:method-model}, and $T_e/T_i = 30$, 10, 3, and 1. 
The ion acoustic signature is found close to the ion plasma frequency $f_{pi}=f_{pe}\sqrt{m_e/m_i}$, i.e. $f_{pi,\mathrm{H^+}}\simeq 2.3\%\,f_{pe}$ for protons and $f_{pi,\mathrm{H_2O^+}}\simeq 0.55\%\,f_{pe}$ for water ions. The results are consistent with those of \cite{Grard1968} and, for the self-admittance of a single probe, \citet{Homonick1973}, who similarly found the ion acoustic contribution to increase with $T_e/T_i$. Its maximum shifts towards higher frequencies as $T_e/T_i$ decreases, for both species. To leading order in $\sqrt{m_e/m_i}$, the ion signature does not depend on the ion mass: at $\omega \sim \omega_{pi}$, $\zeta_e \ll 1$ for the wavenumbers probed by the antennas, so that the electron term reduces to its Boltzmann limit, while $\zeta_i = (\omega/\omega_{pi})\sqrt{T_e/T_i}/(k\sqrt{2})$ (Eqs.~(\ref{eq:dielectric}) and (\ref{eq:doppler})).
Once frequencies are normalized to $f_{pi}$, the signature thus depends only on $T_e/T_i$ and on the probe dimensions relative to $\lambda_{De}$, as noted by \citet{Grard1968} and seen in Fig.~\ref{fig:spectra_vSW0000}. For a known electron population (derived from the electron resonance), the amplitude of the ion signature therefore constrains $T_e/T_i$, and its frequency relative to $f_{pe}$ the ion mass. Figure~\ref{fig:separability} (Supplementary material~\ref{app:separability}) illustrates this for the chosen probe geometry and three values of $\lambda_{De}$: for a given $\lambda_{De}$, the peak amplitude increases monotonically with $T_e/T_i$, while the peak frequency normalized to $f_{pi}$ decreases towards values of order unity, both being nearly the same for protons and water ions. 
The relevance of these $T_e/T_i$ values to space plasma conditions is discussed in Sect.~\ref{sect:whereIon}. 
Movies provided online as Supplementary Material illustrate the evolution of the mutual impedance spectrum with $n_e$, $T_e$, $T_e/T_i$ and $T_i$, including the electron contribution,  which appears relatively weak compared with the ion signature in Fig.~\ref{fig:spectra_vSW0000} (Sect.~\ref{sec:spectrum_shape}).

\vspace{-0.4cm}

%%%%%%%%%%%%%%%%%%%%%%%%%%%%%%%%%%%%%%%%%%%%%%%%%%%%%%%%%%%%%%
\section{Discussion}
\label{sec:discussion}

\subsection{Spectrum shape}
\label{sec:spectrum_shape}

In mutual impedance spectra, the electron signature peaks at the plasma frequency when the emitter-receiver distance is large compared with the Debye length, and becomes broader, with a cut-off at the plasma frequency, when this distance is of the order of the Debye length \citep{gilet_electrostatic_2017}, as in Fig.~\ref{fig:spectra_vSW0000}. The ion signature, however, remains clearly detectable in Fig.~\ref{fig:spectra_vSW0000}, although the (electron) Debye length is of the order of the antenna length. This suggests that its amplitude is more directly related to the ion Debye length $\lambda_{Di}$, the characteristic spatial scale over which ion charge-density perturbations are screened, rather than to $\lambda_{De}$. Here, $\lambda_{Di} \approx 0.06$~m for $T_e/T_i = 30$, sufficiently small compared with the inter-sensor distance to effectively probe the ion response, resulting in a pronounced ion contribution for a large enough $T_e/T_i$. As shown in the Supplementary Material (movie available online), varying $T_e$ at fixed $T_i$ only changes the electron contribution, while varying $T_i$ at fixed $T_e$ only modifies the ion contribution, which further illustrates the distinct sensitivity of the two spectral components to $\lambda_{De}$ and ion Debye length $\lambda_{Di}$.

\vspace{-0.4cm}

\subsection{Where could ion signatures be observed?}
\label{sect:whereIon}

As seen in Fig.~\ref{fig:spectra_vSW0000}, the visibility of the ion acoustic signature strongly depends on $T_e/T_i$, with more favorable conditions for detection at large $T_e/T_i$. Ion signatures are therefore more likely to be observed in plasma environments where $T_e$ naturally exceeds $T_i$ in this favorable range, such as in cometary ionospheres, which combine a cold ion population and a comparatively warm electron population. At comet 67P/Churyumov-Gerasimenko, ion acoustic waves were observed between 15 and 30~km from the nucleus in a plasma dominated by cold water-group ions (a few $10^{-2}$~eV) drifting at about 3~km~s$^{-1}$, together with cold ($k_BT_e \simeq 0.2$~eV) and warm ($k_BT_e \simeq 2$~eV) electron populations \citep{gunell2021ion}, i.e. $T_e/T_i$ of the order of a few tens. At the observed electron density of $\sim$$1600$~cm$^{-3}$, $f_{pe}\simeq360$~kHz and $f_{pi,\mathrm{H_2O^+}}\simeq2$~kHz, so that the water-group ion signature lies below the frequency range of e.g. RPC-MIP (7~kHz--3.5~MHz).

The pristine solar wind, in contrast, appears to be a much less favorable environment, since electron and proton temperatures are of the same order \citep{wilson2018statistical}, 
a regime in which ion acoustic waves are Landau damped as soon as they leave the region where they are generated \citep{henrietal2010}. However, a local plateau in the velocity distribution function at the wave phase velocity has been shown to inhibit Landau damping \citep{Valentinietal2011,Valentinietal2012}, and hybrid Vlasov-Maxwell simulations have shown that short-wavelength electrostatic fluctuations survive in solar wind conditions ($T_e \simeq T_i$) despite the strong Landau damping predicted by linear theory \citep{Valentini2011ApJ}. The ion acoustic signal could then become visible even for $T_e \simeq T_i$. For favorable high-density solar wind conditions ($n_e \sim 30$~cm$^{-3}$, $f_{pe}\sim50$~kHz, $f_{pi}\sim1$~kHz), detecting the proton ion acoustic signature would require measurements extending down to a few hundred Hz.

\vspace{-0.1cm}

\subsection{Implications for space missions and future mutual impedance probe development}

Future mutual impedance probes should account for the diversity of plasma environments expected at different Solar System bodies, the required frequency range depending primarily on the electron plasma frequency and on the ion acoustic wave frequencies addressed in this work. 
Table~\ref{table_missions} (Supplementary material~\ref{app:table}) summarizes indicative frequency ranges for different potential mission targets, as guidelines for future instrument development.

For several environments cited, mutual impedance instruments are in flight or in preparation; we assess whether they could detect ion signatures.
Previous mission ESA Rosetta, whose RPC-MIP operated above 7~kHz \citep{trotignon_rpc-mip_2007}, did not cover the frequencies of the ion acoustic signatures expected for the cometary plasma conditions considered here (2 kHz). 
For JUICE, RPWI/MIME instrument will cover the frequency range from 3~kHz to 3~MHz \citep{wahlundetal2025}, which is well suited to electron plasma signatures but does not extend to sufficiently low frequencies to detect ion signatures (0.3 kHz) in the plasma disk, and is only marginally suitable for probing the ionosphere of Ganymede ($\sim$3 kHz). 
For Comet Interceptor, DFP-COMPLIMENT will perform mutual impedance measurements from 3~kHz to 1.4~MHz \citep{jones_comet_2024}, well suited to the electron signature; its electric field measurements extend down to 1~Hz, but do not provide a mutual impedance diagnostic at such low frequencies. 
The ion acoustic signature lying between 0.31 and 3.1~kHz throughout a cometary coma, it would fall below the instrumental band in most of the coma, and at best at its lower edge in the densest regions, where it could not be resolved: it would therefore remain out of reach of DFP-COMPLIMENT. 
For BepiColombo, the PWI/AM$^2$P instrument will operate from 128~Hz to 143~kHz \citep{kasaba_plasma_2020}. This frequency range is suitable for detecting both electron and ion signatures in the magnetosheath, while the lower-frequency coverage may be limiting for ion signatures in the magnetosphere. Such a detection, if achieved, would be the first of an ion signature in a mutual impedance spectrum in space.
Beyond the instrumental frequency range, the plasma drift velocity in the spacecraft frame also matters, since it is expected to shift the ion signature towards higher frequencies. The application to the BepiColombo PWI/AM$^2$P instrument and the addition of a drift velocity to the model are left for future work, as are plasmas with several ion species, including negative ions.

One can also note that estimating the plasma density from measurements performed at frequencies well below the electron plasma frequency could be particularly valuable for missions where reaching $f_{pe}$ is impractical.
In such cases, the ion plasma frequency could provide an indirect estimate of the electron plasma frequency, and hence of the plasma density, provided that the dominant ion species is known and that $T_e/T_i$ is sufficiently large for the ion signature to be detectable. 
Moreover, for sufficiently large $T_e/T_i$, the enhanced ion resonance peak may facilitate its detection by improving its contrast relative to measurement noise.

\vspace{-0.5cm}

%%%%%%%%%%%%%%%%%%%%%%%%%%%%%%%%%%%%%%%%%%%%%%%%%%%%%%%%%%%%%%
\section{Summary and conclusions}

In this paper, we extended the mutual impedance instrumental response model to include the contribution of an ion population, in addition to the electron population.  
The resulting dielectric function was validated against WHAMP, and used to compute representative mutual impedance spectra. The ion acoustic wave signature is visible in these spectra, and becomes more prominent as $T_e/T_i$ increases, i.e., as electrons become hotter relative to ions. Normalized to $f_{pi}$, this signature does not depend on the ion species, as anticipated by \citet{Grard1968}, so that its amplitude constrains $T_e/T_i$ and, for a known $T_e/T_i$, its frequency constrains the ion mass. 

These results open the possibility of detecting ion signatures in mutual impedance measurements in planetary plasmas where electrons are hotter than ions, provided that the instrument frequency range extends below the local ion plasma frequency. With first measurements expected in early 2027, BepiColombo is a particularly relevant candidate for such a detection, and will be the object of a dedicated study in future work.

%%%%%%%%%%%%%%%%%%%%%%%%%%%%%%%%%%%%%%%%%%%%%%%%%%%%%%%%%%%%%%
\begin{acknowledgements}
      The authors acknowledge financial support from the Centre national d’études spatiales (CNES), France (ROR: https://ror.org/04h1h0y33), within the framework of the JUICE, BepiColombo and Comet Interceptor space missions.
      P. Dazzi would like to acknowledge the support of the Research Foundation-Flanders (FWO), HELIOSKILL project (Grant No. G0B9923N).
\end{acknowledgements}

\vspace{-0.5cm}

\bibliographystyle{aa}  % ou alpha, unsrt…
\bibliography{references_2}

%%%%%%%%%%%%%%%%%%%%%%%%%%%%%%%%%%%%%%%%%%%%%%%%%%%%%%%%%%%%%%%
% Appendices must be placed after   \end{thebibliography}
% They will be placed automatically on a new page.
%%%%%%%%%%%%%%%%%%%%%%%%%%%%%%%%%%%%%%%%%%%%%%%%%%%%%%%%%%%%%%%
\begin{appendix}
\onecolumn
\nolinenumbers

\section{Variation of the spectrum shape depending on the plasma parameters}

Four movies are provided online in the Supplementary Material to illustrate the evolution of the mutual impedance spectrum as a function of the following plasma parameters:
\begin{itemize}
    \item $n_e$,
    \item $T_e$ at fixed $T_e/T_i$ (and thus $T_i$ varying proportionally),
    \item $T_e$ at fixed $T_i$,
    \item $T_i$ (equivalently, $T_e/T_i$).
\end{itemize}

\section{Separability of the ion signature}
\label{app:separability}

\begin{figure}[ht!]
\centering
\includegraphics[width=.75\hsize]{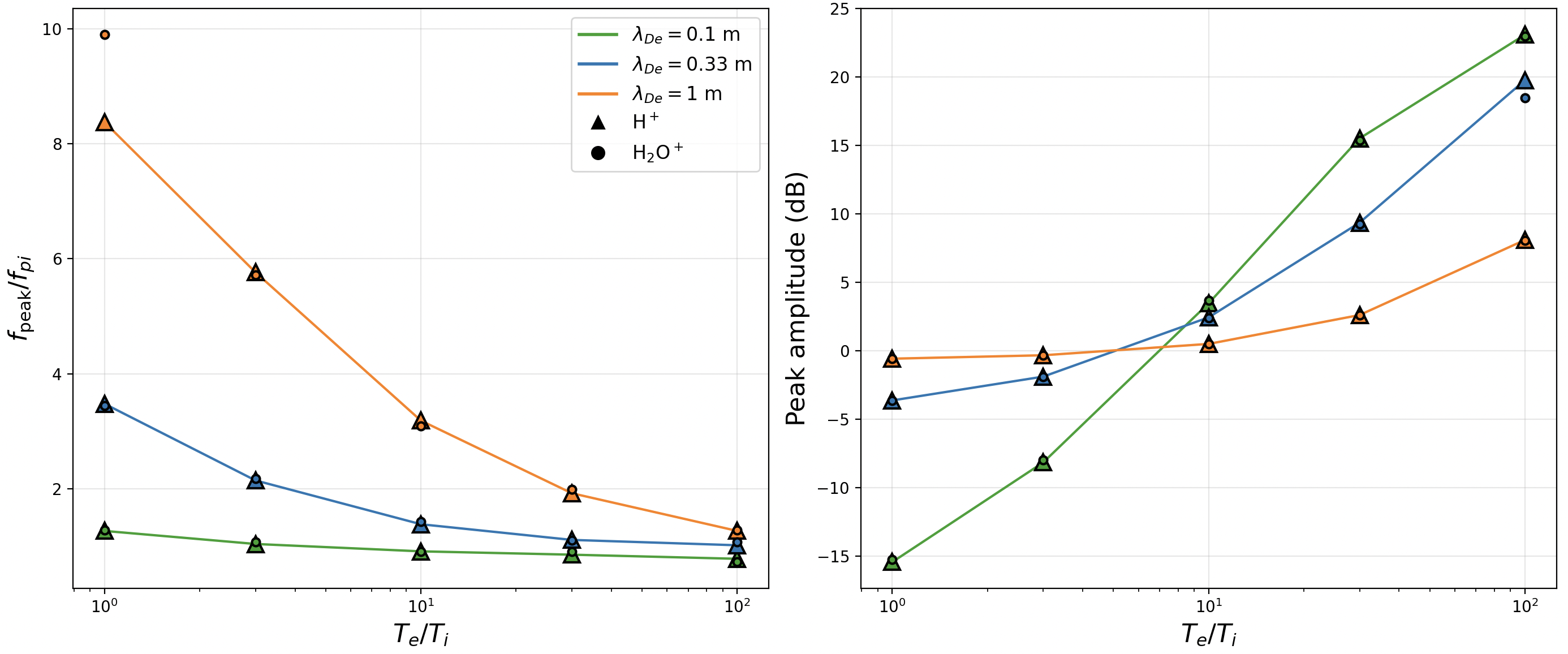}
\caption{Frequency (a) and amplitude (b) of the maximum of the ion signature as functions of $T_e/T_i$, for $\lambda_{De} = 0.1$, $0.33$ (as in Fig.~\ref{fig:spectra_vSW0000}), and $1$~m. The frequency is normalized to $f_{pi}$ and the amplitude to the vacuum mutual impedance. Triangle symbols: protons; circle symbols: water ions (H$_2$O$^+$). 
The mean absolute differences between proton and water-ion results are less than $4\%$ in frequency and $0.16$~dB in amplitude.
The maximum is searched between 0.3 and 6~$f_{pi}$. }
\label{fig:separability}
\end{figure}

Figure~\ref{fig:separability} gives the frequency and amplitude of the maximum of the ion signature as functions of $T_e/T_i$, for the geometry described in Sect.~\ref{sec:method-model} and three values of $\lambda_{De}$, corresponding to emitter-receiver distances of 4, 1.2, and 0.4~$\lambda_{De}$. 

\section{Projections for development of mutual impedance probes for future space missions}
\label{app:table}

We summarize in Table~\ref{table_missions} indicative frequency ranges for different potential mission targets, as guidelines for future instrument development.

\begin{table*}[ht!]
\centering
\footnotesize
\setlength{\tabcolsep}{2.5pt}
   \caption{Representative electron density and electron and ion plasma frequencies in potential targets of mutual impedance experiments.}
   \label{table_missions}
   \begin{tabular}{l c c c c c}
\hline\hline
     Environment & Ion & $n_e$ [cm$^{-3}$] & $f_{pe}$ [kHz] & $f_{pi}$ [kHz] & Reference for $n_e$ \\ \hline
     Mercury, magnetosheath & H$^+$ & $\sim$30 -- 210 & 49 -- 130 & 1.1 -- 3.0 & $2\times$ solar wind$^{a}$ \\
     Mercury, magnetosphere & H$^+$ & 0.1 -- 1 & 2.8 -- 9.0 & 0.066 -- 0.21 & 1  \\
     Earth, plasmasphere & H$^+$ & $\sim10^2$ -- $10^3$ & 90 -- 280 & 2.1 -- 6.6 & 2 \\
     Earth, ionosphere (F region) & O$^+$ & $\sim10^4$ -- $10^6$ & 900 -- 9000 & 5.2 -- 52 & 3 \\
     Venus, ionosphere (dayside)$^{b}$ & O$_2^+$, O$^+$ & $\sim10^2$ -- $6\times10^5$ & 90 -- 7000 & 0.52 (O$^+$) -- 29 (O$_2^+$) & 4,5 \\
     Mars, ionosphere (dayside)$^{b}$ & O$_2^+$, O$^+$ & $\sim10^2$ -- $2.5\times10^5$ & 90 -- 4500 & 0.52 (O$^+$) -- 19 (O$_2^+$) & 6 \\
     Jupiter, plasma disk (10 -- 30 $R_J$) & O$^+$, S$^+$ & 0.1 -- 30 & 2.8 -- 49 & 0.012 (S$^+$) -- 0.29 (O$^+$) & 7  \\
     Europa, ionosphere & ? & $\lesssim 10^4$ & $\lesssim 900$ & ? & 8 \\
     Ganymede, ionosphere & O$_2^+$, O$^+$ & $\lesssim 2500$ & $\lesssim 450$ & $\lesssim 1.9$ (O$_2^+$), 2.6 (O$^+$) & 9 \\
     Comet, coma ($10^3$ -- $10^5$ km) & H$_2$O$^+$ & 40 -- 4000 & 57 -- 570 & 0.31 -- 3.1 & 10 \\
     Comet 67P, 15 -- 30 km (2 au) & H$_2$O$^+$ & $\sim$1600 & 360 & 2.0 & 11 \\
     \hline
   \end{tabular}
   \tablefoot{
   Representative electron density and electron and ion plasma frequencies are shown as typical ranges, not strict extrema. For $k\lambda_{De} \gg 1$ at $\lambda = 2$~m (twice the receiver-receiver distance), the ion acoustic frequency is close to $f_{pi}$; for $k\lambda_{De} \ll 1$, it is lower, $\simeq c_s/\lambda$. Doppler shifts are not included.
   $^{(a)}$Twice the solar wind density at Mercury's orbit \citep{milillo_investigating_2020} considering a moderate compression consistent with the low Alfvenic Mach number of the solar, 2--5 \citep{milillo_investigating_2020}. $^{(b)}$Lower bound: topside ionosphere near the ionopause (O$^+$); upper bound: dayside main peak (O$_2^+$) at high solar activity.}
   \tablebib{(1)~\citet{kasaba_plasma_2020}; (2)~\citet{Carpenter1992}; (3)~\citet{NASA2018}; (4)~\citet{Kliore1967}; (5)~\citet{Howard1974}; (6)~\citet{Withers2009}; (7)~\citet{wahlundetal2025}; (8)~\citet{Kliore1997}; (9)~\citet{eviatar_ionosphere_2001}; (10)~\citet{Edberg2022}; (11)~\citet{gunell2021ion}.}
\end{table*}

\end{appendix}

\end{document}